# Ampere-Class Large-Periphery Multifinger $Al_{0.65}Ga_{0.35}N$-Channel HEMTs

Abdullah Al Mamun Mazumder[1*], Mafruda Rahman[1], Tariq Jamil[1], Muhammad Ali[1], Ankit Malik[1], Anthony Joyce[1], Manoj Kumar Chandra Mohan[1], Emils Gustav Benjamin Jurcik[2], Alexander Lyons[2], Grigory Simin[1], Samuel Graham[2], and Asif Khan[1]

[1]*Department of Electrical Engineering, University of South Carolina, Columbia, SC 29208, USA*

[2]*Department of Mechanical Engineering, University of Maryland, Maryland, MD 20742 USA*

**Authors to contact:** mazumdea@email.sc.edu

**We demonstrate large-periphery multifinger $Al_{0.65}Ga_{0.35}N$-channel high-electron mobility transistors on sapphire for high-current operation. Devices with gate peripheries of 0.1–6 mm were fabricated with identical gate length of 1.5 µm, source-to-gate spacing of 2 µm, and gate-to-drain spacing of 4.5 µm. Absolute DC drain current increases from 0.027 to 0.86 A, while pulsed drain current increases from 0.033 to 1.35 A, with an ON/OFF ratio exceeding $10^6$ and gate leakage below $10^{-6}$ A/mm at $V_G$= -30V. The 6-mm device sustains 455 V three-terminal breakdown. These results demonstrate scalable high-current operation in extreme-bandgap AlGaN power transistors.**

Extreme-bandgap (EBG) $Al_xGa_{1-x}N$ (x > 0.6) semiconductor materials are being actively investigated for next-generation power electronics because their large bandgaps ($E_G \approx 4.5–6.2$ eV), high critical electric fields ($E_c \approx 5–12$ MV/cm), high saturation velocity ($v_{sat}$ = 1.3-1.6 × $10^7$ cm/s), and excellent thermal conductivity ($\kappa$ = 2.8–3.2 W/cm·K) offer the potential for operation beyond the limits of conventional Si and wide-bandgap (WBG) semiconductors [1-6]. Consequently, significant research endeavors have been directed toward the advancement of high-electron-mobility transistors (HEMTs) employing $Al_xGa_{1-x}N$ (x>0.6) channels, with recent demonstrations highlighting their potential for high-power [7-12], high-frequency [13, 14], and high-temperature [15-17] electronic applications.

Despite this advancement, most reported EBG AlGaN-channel HEMTs have been demonstrated with relatively small device peripheries. However, power transistors require not only high blocking-voltage capability but also large absolute current handling, requiring the transition from individual device cells to large-periphery multifinger architectures [18]. Such scaling is particularly challenging for EBG AlGaN channels because reduced electron mobility, high sheet resistance, and relatively high contact resistance inherently constrain on-state current capability. Therefore, demonstrating effective current scaling in large periphery multifinger devices is critical for assessing the practical viability of EBG AlGaN channel HEMTs for high-power electronics.

Multifinger architectures are widely employed to increase the effective channel width and total device periphery, thereby enabling higher absolute drain-current capability [18-20]. In conventional AlGaN/GaN high-electron-mobility transistors, increasing the number and width of gate fingers has been extensively employed to enhance absolute current and output-power capability [21,22]. Experimental studies have further shown that drain current, transconductance, and on resistance depend strongly on total gate width and multifinger configuration [23]. However, increasing the device periphery also introduces additional challenges, including nonideal current scaling, distributed gate and interconnect resistance, self-heating, and thermal crosstalk between adjacent finger [24-26]. Thermal coupling becomes increasingly significant in dense multifinger structures and can degrade the normalized current and on-state performance as the number of fingers increases [23, 27].

In contrast to conventional GaN-channel devices, large-periphery current scaling in EBG AlGaN-channel transistors remains largely unexplored. Understanding whether the current capability of these relatively resistive channels can be effectively scaled through multifinger integration is therefore essential for assessing their practical power-device potential. In this work, we investigate the scaling of $Al_{0.65}Ga_{0.35}N$-channel high-electron-mobility transistors from a single-finger device to multifinger structures with total gate peripheries ranging from 0.1 to 6 mm, while maintaining identical unit-cell dimensions. The large-periphery devices exhibit systematic scaling of absolute drain current, reaching 0.86 A under DC operation and 1.35 A under pulsed operation with a pulse width of 0.5 μs and a duty cycle of 0.05% for the 6-mm-wide device, while maintaining effective gate modulation and OFF-state blocking capability. These results demonstrate the feasibility of extending EBG Al-rich AlGaN channels from individual transistor cells toward high-absolute-current power devices.

The HEMT heterostructure was grown by metal-organic chemical vapor deposition (MOCVD) on a sapphire substrate with a 2.6 μm thick AlN buffer. As illustrated in Fig. 1 (a), the epitaxial structure consists of a 140-nm unintentionally doped (UID) $Al_{0.85}Ga_{0.15}N$ back-barrier layer, a 100-nm UID $Al_{0.65}Ga_{0.35}N$ channel layer and a polarization-engineered AlN spacer for enhanced two-dimensional electron gas (2DEG) confinement, followed by a 25-nm $Al_{0.85}Ga_{0.15}N$ barrier layer. For ohmic-contact engineering, a 100nm reverse-composition-graded (RGL) heavily doped $n^{++}$- $Al_{0.87→0.20}Ga_{0.13→0.80}N$ contact layer and a 5-nm $Al_{0.20}Ga_{0.80}N$ cap layer was employed. Device fabrication began with mesa isolation using $Cl_2$-based inductively coupled plasma reactive-ion etching (ICP-RIE), followed by selective removal of the reverse-graded contact layer from the access regions using a low-rate $BCl_3/Cl_2$ ICP-RIE process. Ti/Al/Ti/Au (15/70/30/50 nm) source/drain contacts were then deposited by electron-beam evaporation and annealed at 950 °C in $N_2$ ambient to form ohmic contacts. Subsequently, a 10-nm $SiO_2$ gate dielectric was deposited by plasma-enhanced chemical vapor deposition, followed by Ni/Au (100/400 nm) gate metallization. Finally, Ti/Au (100/500 nm) interconnect/probe-pad metallization was deposited to electrically connect the source and drain electrodes of the multifinger structure. Figure 1(b) shows an optical micrograph of the fabricated 10-finger device, illustrating the common source and drain interconnects and gate contacts used to electrically connect the individual unit cells. Figure 1(c) presents a magnified SEM image of the multifinger active region, highlighting the alternating source and drain electrodes and the gate fingers distributed across the device periphery.

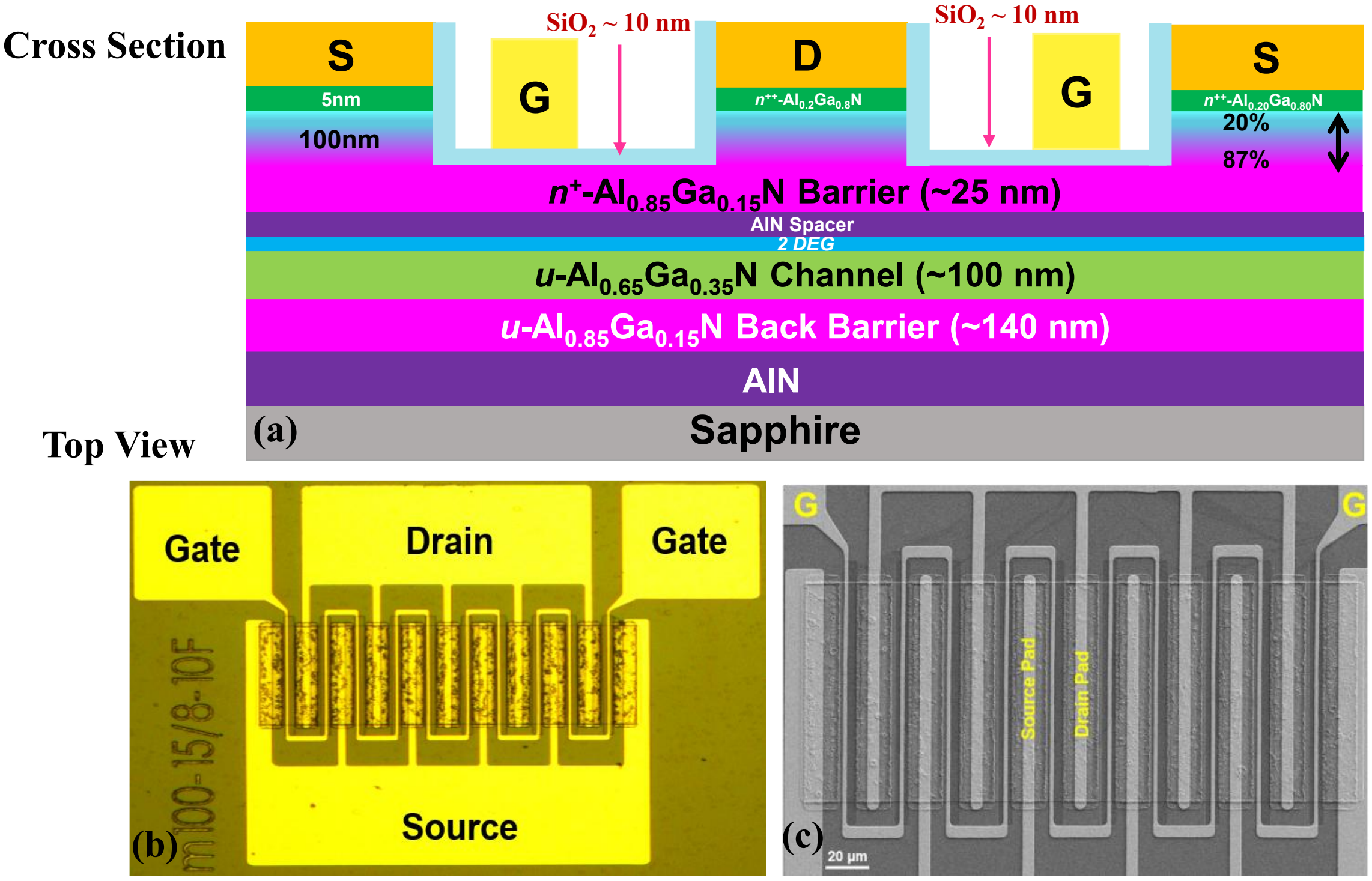

**Fig. 1.** (a) Schematic cross-sectional view of the AlGaN-channel high-electron-mobility transistor epitaxial structure. Top view: (b) Optical micrograph and (c) Magnified SEM image, of the fabricated 10-finger device showing the source, drain, and gate interconnections.

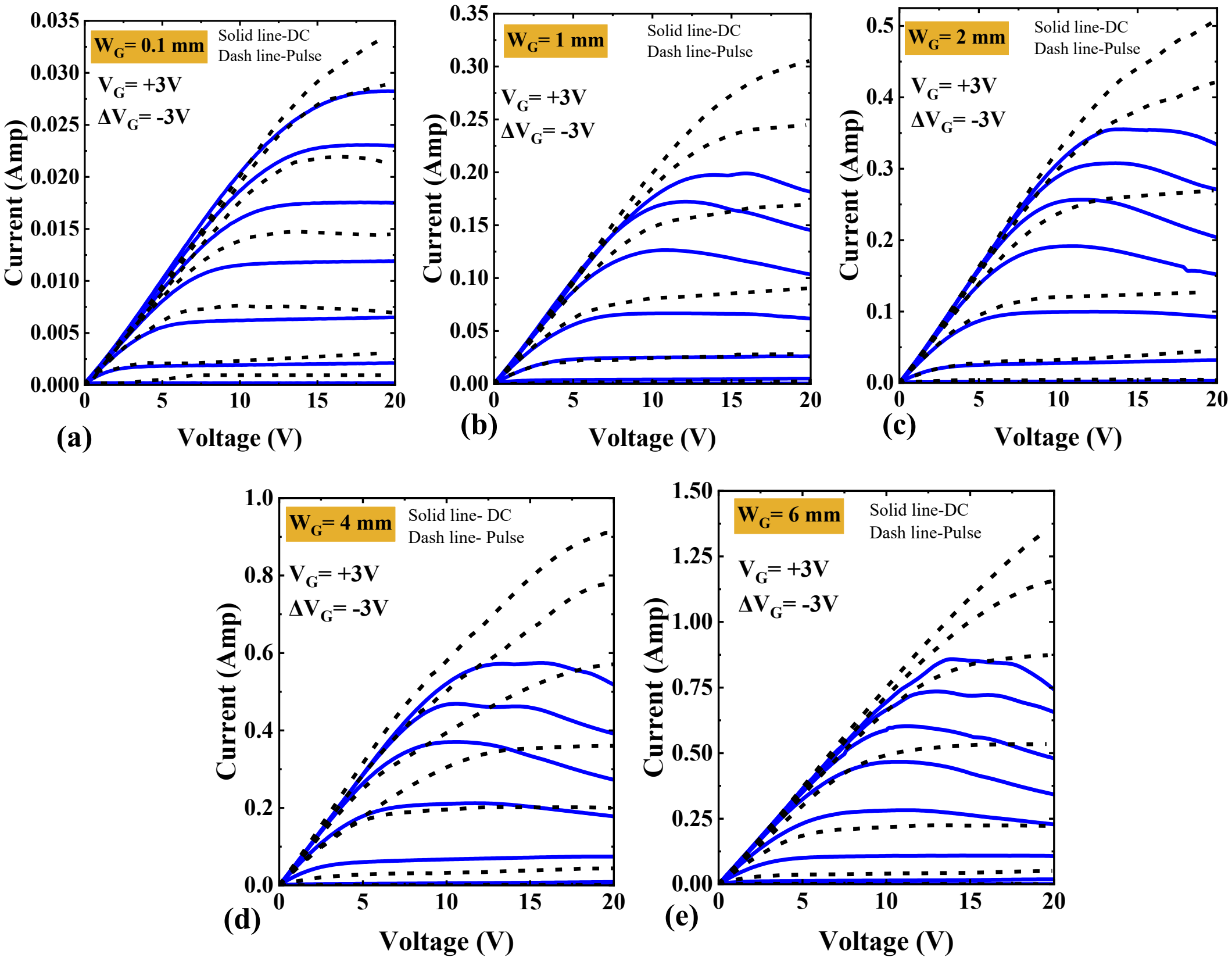

**Fig. 2.** DC and pulse output characteristics of $Al_{0.65}Ga_{0.35}N$-channel devices with total gate peripheries of (a) 0.1 mm, (b) 1 mm, (c) 2 mm, (d) 4 mm, and (e) 6 mm, measured with $V_G$ up to +3V.

Figure 2(a)–(e) presents the DC and pulse output characteristics of AlGaN-channel transistors with total gate peripheries of 0.1 (1 Finger), 1 (10 Finger), 2 (20 Finger), 4 (40 Finger), and 6 (60 Finger) mm, respectively, for gate-bias ($V_G$) up to +3 V, with $\Delta V_G$ = -3 V. Pulsed output characteristics were measured using a pulse width of 0.5 µs and a period of 1 ms, corresponding to a duty cycle of 0.05%. As seen from the data a systematic increase in absolute drain current is observed with increasing device periphery, demonstrating effective parallel scaling of the multifinger architecture. The maximum DC drain current increases from approximately 0.027 A for the 0.1-mm device to 0.86 A for the 6-mm device, corresponding to a nearly 32-fold enhancement in absolute current. At higher drain biases, the larger-periphery devices exhibit increasingly pronounced current droop after saturation, consistent with enhanced self-heating and inter-finger thermal coupling as the device periphery and dissipated power increase [8, 23]. This thermal limitation is expected to be substantially mitigated by employing bulk AlN substrates, device structures on which have previously been demonstrated by our group [8]. In pulsed I–V measurements, we attained a current of up to 1.35 A at $V_{DS}$= 20 V and $V_{GS}$= +3 V for 6mm gate

width device. To the best of our knowledge, this represents one of the highest reported absolute drain currents for a single on-wafer extreme-bandgap $Al_xGa_{1-x}N$-channel transistor ($x > 0.6$).

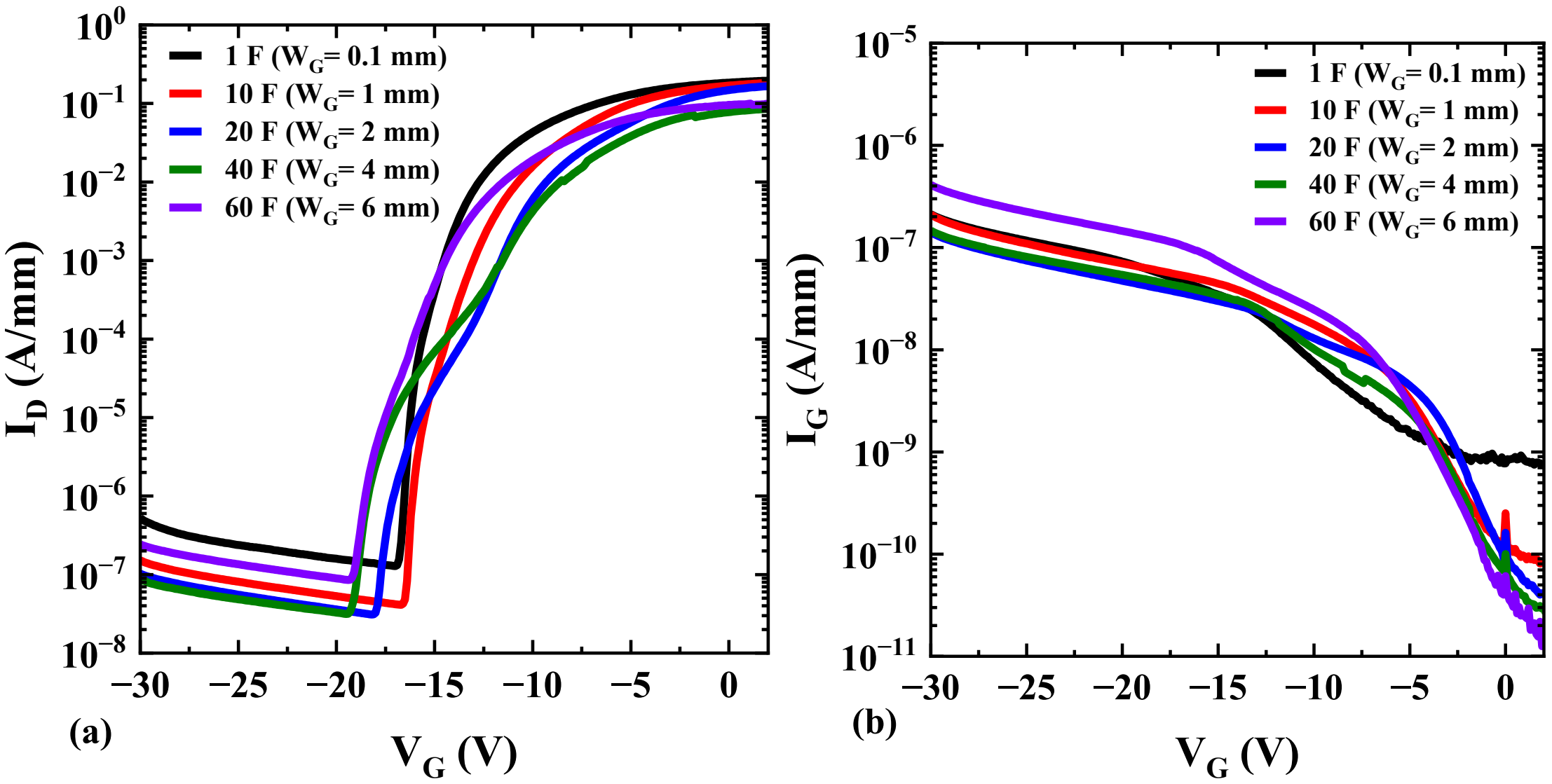

**Fig. 3.** Normalized (a) transfer ($I_D$-$V_G$) characteristics and (b) gate-current ($I_G$-$V_G$) characteristics at $V_{DS}$ = +10V are shown fordevices with total gate peripheries ranging from 0.1 to 6 mm, demonstrating effective gate modulation and low gate leakage across the investigated device peripheries.

Figure 3(a) presents the normalized transfer characteristics ($I_D$-$V_G$) at $V_{DS}$ = 10 V for devices with total gate peripheries ranging from 0.1 to 6 mm. All devices exhibit clear gate modulation with an ON/OFF current ratio exceeding $10^6$, demonstrating effective electrostatic control even at the largest device periphery. The threshold characteristics remain comparable across the multifinger structures, with the observed variations at larger gate peripheries likely arising from nonuniform reverse-graded layer (RGL) etching and device-to-device process variations. Figure 3(b) shows the corresponding normalized leakage gate-current characteristics ($I_G$-$V_G$) at $V_{DS}$ = 10V. The low gate-current density, on the order of $10^{-7}$ – $10^{-11}$ A/mm over the measured bias range upto $V_{GS}$= 30V, indicates that the observed drain-current scaling is achieved without a substantial increase in normalized gate leakage.

Figure 4 compares the absolute drain current and normalized current density under DC and pulsed operation as a function of total gate width. The absolute current reaching 0.86 A under DC operation and 1.35 A under pulsed operation for the 6-mm device. The increase is sublinear as evident from the corresponding decrease of normalized current density from 268 to 143 mA/mm under DC and 334 to 225 mA/mm under pulse measurements. We attribute the reduction in current density to self-heating in large-periphery devices [27]. Due to low thermal conductance of sapphire substrate, a significant portion of generated heat flows in a lateral direction thus increasing inter-finger thermal coupling.

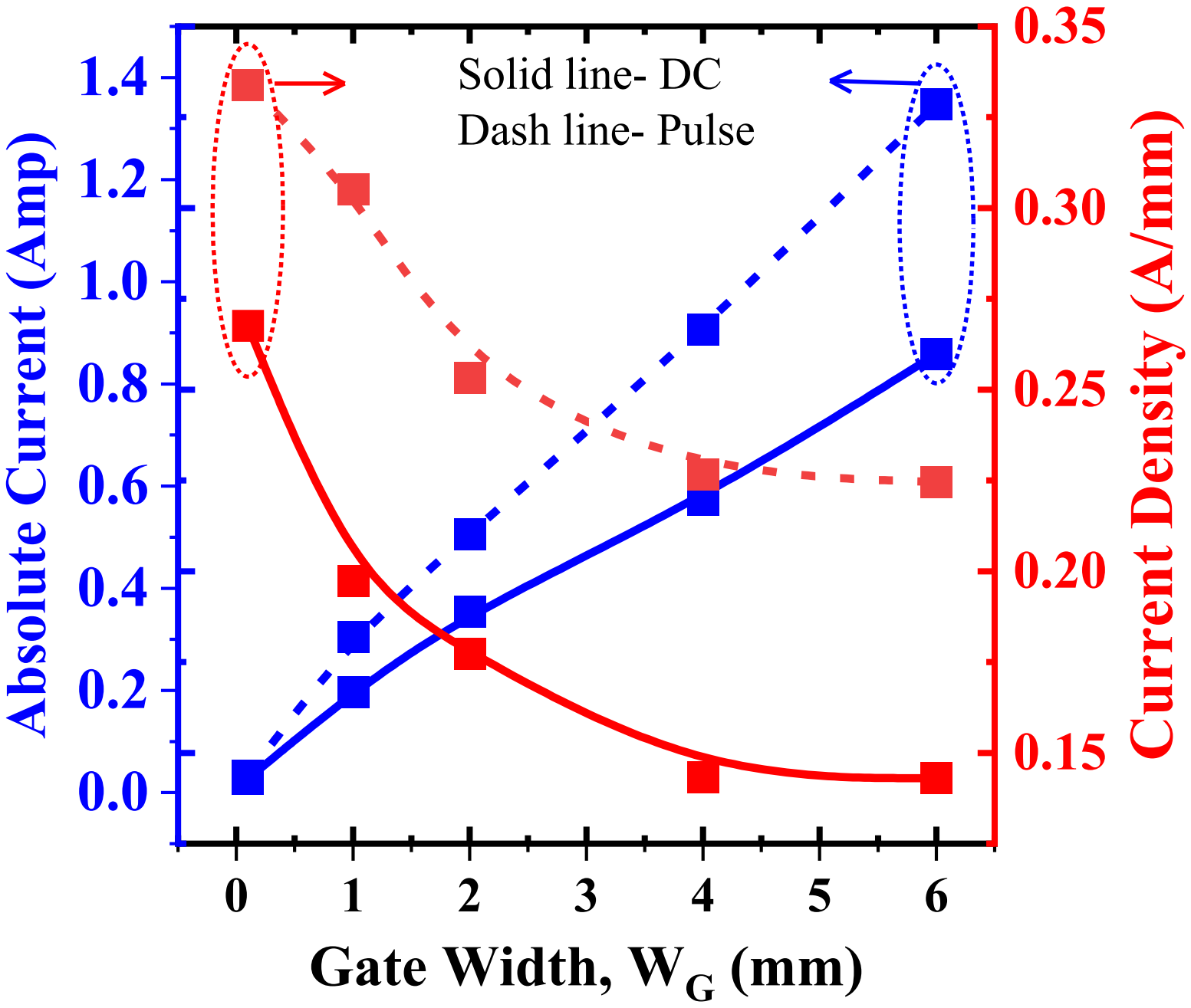

**Fig. 4.** Dependence of both DC and pulse absolute drain current (left y-axis) and normalized drain-current density (right y-axis) on total gate periphery.

Figure 5(a) presents the three-terminal OFF-state breakdown characteristics as a function of device periphery. The measured breakdown voltages ($V_{BR}$) are 775, 718, 620, 604, and 455 V for the 1-, 10-, 20-, 40-, and 60-finger devices, respectively. Despite the reduction in breakdown voltage with increasing periphery, the 6-mm-wide, 60-finger device sustains 455 V while providing an absolute ON-state current of 0.86 A, demonstrating simultaneous high-current conduction and substantial OFF-state blocking capability. Post-breakdown inspection reveals a distinct change in the failure behavior with increasing finger number. While devices up to 10 fingers exhibit relatively uniform catastrophic damage across the active region, devices with 20 or more fingers predominantly show localized failure within the central portion of the multifinger array, as illustrated in Fig. 5(b). This behavior is consistent with previously reported thermal-crosstalk studies of multifinger GaN transistors [23, 27], where adjacent fingers restrict lateral heat dissipation and mutually heat one another, producing the highest temperature near the center of the array and progressively lower temperatures toward the outer fingers.

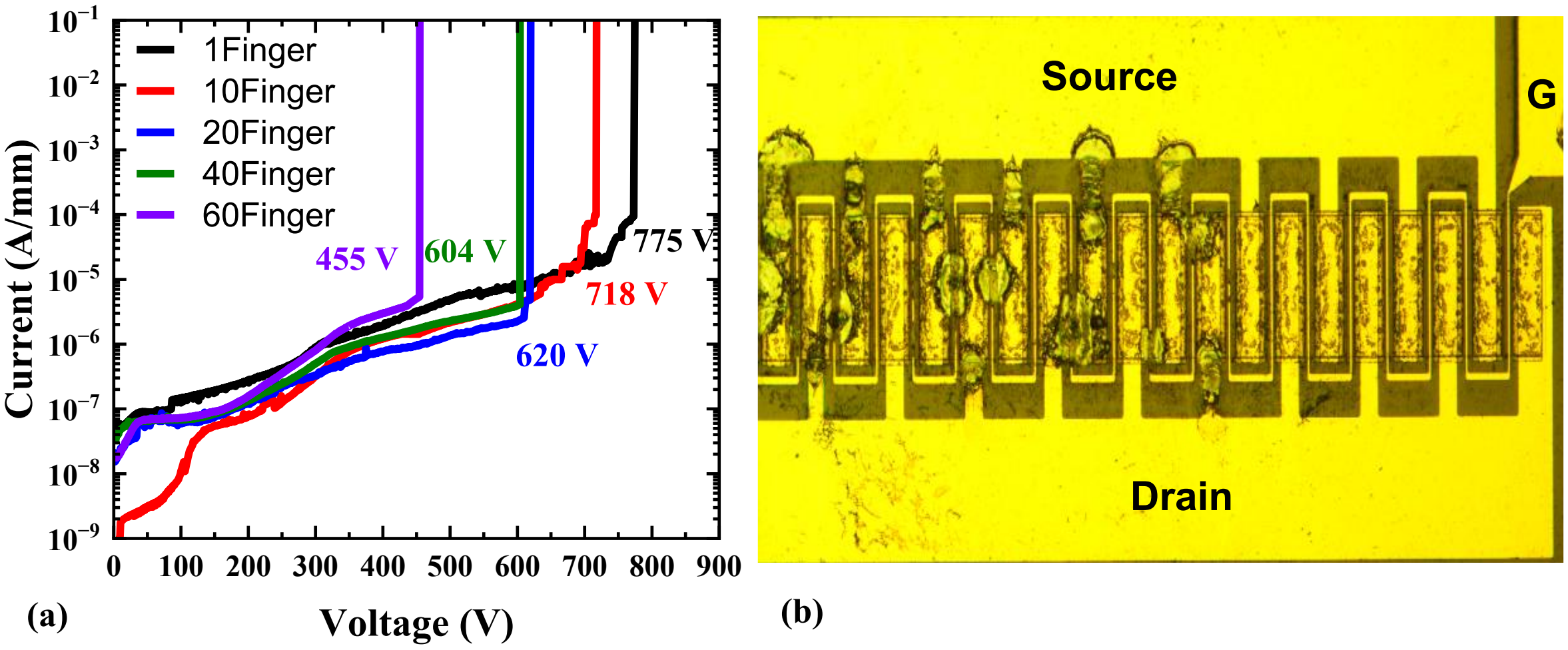

**Fig. 5.** (a) Three-terminal OFF-state breakdown characteristics of devices with different total gate peripheries. (b) Optical micrograph of a 20-finger portion of the 40-finger device following catastrophic breakdown, showing localized failure within the multifinger structure.

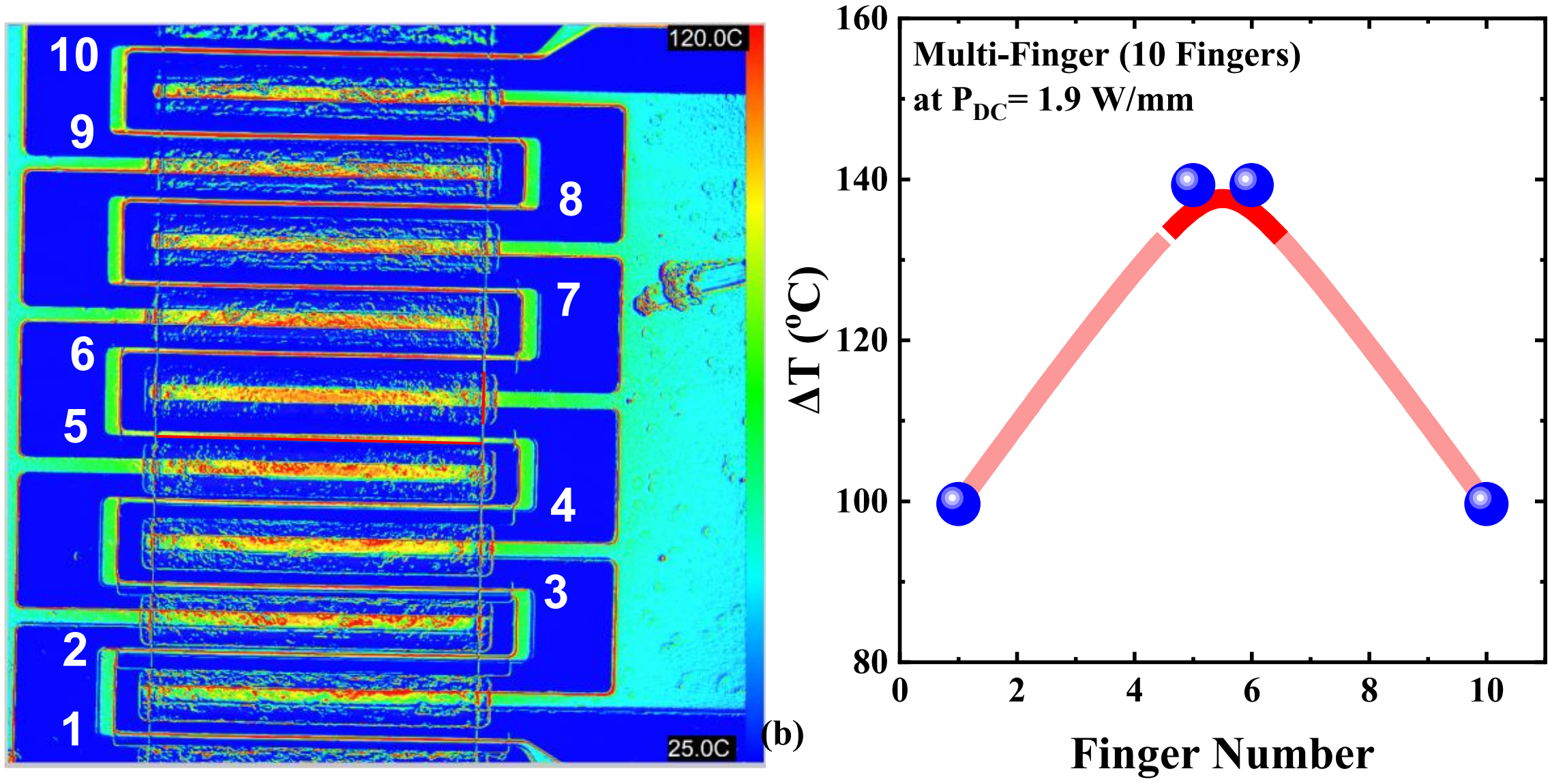

**Fig. 6.** (a) On-state thermoreflectance thermal image of the 10-finger $Al_{0.65}Ga_{0.35}N$-channel device measured at $V_G = 0$ V and $V_D = 12$ V, corresponding to a dissipated power density of $P_{DC} = 1.9$ W/mm. (b) Measured temperature distribution across selected fingers, revealing an approximately 40 °C higher temperature at the central fingers than at the outermost fingers, consistent with pronounced inter-finger thermal coupling.

To further investigate thermal crosstalk in the multifinger architecture, on-state thermoreflectance imaging was performed on a 10-finger device at $V_{GS} = 0$ V and $V_{DS} = 12$ V, corresponding to a dissipated power density of 1.9 W/mm, as shown in Fig. 6(a). The 10-finger structure was selected because the larger-periphery devices exceeded the field of view of the measurement objective. The thermal image reveals a nonuniform temperature distribution across the finger array, with pronounced heating near the center and progressively lower temperatures toward the outer fingers. This behavior suggests that heat generated by neighboring fingers contributes to the temperature rise of the central active regions through thermal crosstalk. Figure 6(b) quantifies this spatial variation, showing a maximum temperature of 139.26 °C at the fifth finger, compared with approximately 99.65 °C at the first and tenth fingers, corresponding to a temperature difference of nearly 40 °C. Unlike single-finger devices, where self-heating is the primary thermal contribution, multifinger structures experience additional mutual heating between adjacent fingers, leading to increased thermal nonuniformity. These observations highlight the significance of inter-finger thermal coupling in large-periphery AlGaN-channel transistors on sapphire substrate.

In summary, large-periphery $Al_{0.65}Ga_{0.35}N$-channel high-electron-mobility transistors on sapphire were demonstrated for high-current operation. Increasing the gate periphery from 0.1 to 6 mm increased the absolute DC drain current from 0.03 to 0.86 A and pulse current from 0.033 to 1.35 A, while the 6-mm device maintained an ON/OFF ratio $>10^6$ and a three-terminal breakdown voltage of 455 V. The reduction in normalized current density with increasing periphery indicates emerging electrical and electrothermal limitations. These results demonstrate the feasibility of multifinger scaling of EBG AlGaN channels toward high-absolute-current power transistors.

## Acknowledgments

This work is supported by the USC Research Institute for Extreme Electronics, USC grant number 80005646, and the Advance Research Project Agency Energy (ARPA-E) award number DE-AR0001825.